\documentclass[5p,times,twocolumn]{elsarticle}
\makeatletter
\def\ps@pprintTitle{\let\@oddhead\@empty\let\@evenhead\@empty\def\@oddfoot{\footnotesize\itshape Preprint\hfill}\let\@evenfoot\@oddfoot}
\makeatother

\usepackage{amsmath}
\usepackage{amssymb}
\usepackage{xspace}
\usepackage{comment}
\usepackage{xcolor}
\usepackage{soul}
\usepackage{xurl}
\usepackage{hyperref}
\usepackage{booktabs}
\usepackage{array}
\usepackage{tabularx}

\newcommand{\framework}{\textsc{Heracles}\xspace}

\newif\ifanonymous
\anonymousfalse

\begin{document}
\begin{frontmatter}

    \title{Heracles: An AI-Enabled Hybrid Cyber Range for OT Security}

    \ifanonymous\else
    \author[unina]{Francesco Altiero\corref{cor1}}
    \ead{francesco.altiero2@unina.it}
    \author[uncc]{Domenico Cotroneo}
    \ead{d.cotroneo@charlotte.edu}
    \cortext[cor1]{Corresponding author}
    \affiliation[unina]{
        organization={University of Naples Federico II},
        city={Naples},
        postcode={80125},
        country={Italy}
    }
    \affiliation[uncc]{
        organization={University of North Carolina at Charlotte},
        city={Charlotte},
        state={NC},
        postcode={28223},
        country={USA}
    }
    \fi

    \begin{abstract}
        An autonomous defender can isolate a device on an industrial network while the physical process continues to operate at an unintended setpoint.
        Testing such interventions on an operating plant can disrupt production.
        Engineers therefore need a controlled environment where they can observe what prompted a defender to act, which communications its action stopped, and how the process responded.
        We present \framework, a hybrid cyber range for security experiments on operational technology (OT) systems.
        It connects process models, software controllers, and virtual hosts to physical devices in a local testbed.
        It supports hardwired signals, Ethernet, Wi-Fi, and CAN.
        Engineers can change the industrial protocol used by a software controller while keeping its control logic.
        AI agents use the tools available to an operator in their role, and \framework records their observations and actions alongside network traffic and process measurements.
        We evaluate \framework on three processes of a hydroelectric dam, with a Linux laptop hosting the emulated plant and a Raspberry Pi running the structural monitoring instruments and controller.
        In trials with the agents idle, recording increased median host CPU utilization from 4.53\% to 4.78\%.
        All ten periodic nodes completed every scheduled step.
        In a separate episode, the AI defender first isolated the engineering workstation for 245~s during normal operation.
        It later quarantined the attacker 23~s after an unauthorized setpoint change.
        The quarantine blocked further commands from that source, but the altered setpoint remained in effect.
        The auxiliary bus frequency stayed above 50.5~Hz for the last 90.5~s recorded.
    \end{abstract}

\end{frontmatter}

\section{Introduction}
\label{sec:introduction}
Power plants, water treatment facilities, and manufacturing sites rely on Operational Technology (OT) to monitor and control their physical processes~\cite{stouffer2023nist80082r3}.
In 2025, Dragos tracked 119 ransomware groups targeting industrial organizations, compared with 80 in 2024~\cite{dragos2026industrial}.
Attackers are also using artificial intelligence (AI) to carry out intrusions.
In an espionage campaign whose targets included chemical manufacturers, Anthropic reported that an AI agent identified vulnerabilities and carried out much of the operation under human direction~\cite{anthropic2025gtg1002}.

This raises a practical question for plant operators. If an attacker can adapt its actions as an incident unfolds, how should the plant respond?
An automated defender might isolate an engineering workstation to prevent further unauthorized commands.
If the operator needs that same workstation to bring the process back to its normal operating state, the quarantine can also delay recovery.
Before giving a defender that authority, operators need to know what evidence would trigger an intervention, which actions it would prevent, and what would happen to the process afterward.

Testing these decisions on a working plant could interrupt the operation the defender is meant to protect.
A \emph{cyber range} provides a controlled environment that reproduces relevant parts of the system and its network~\cite{nice2023cyberrange}.
In an industrial range, a team can connect a controller to a running process model or use a digital twin of the plant~\cite{vielberth2021digital}.
When both the attacker and the defender are AI agents, the team also needs a record of what each agent observed and did to explain how its actions affected the process.

This work proposes \framework, a hybrid OT cyber range, so that researchers can study how agents behave and software engineers can test the defenses they build.
Both can define an industrial scenario, choose which components to model and which physical devices to connect, and give each agent the tools and network access appropriate to its role.
As the experiment runs, \framework records the agents' exchanges with their models alongside network traffic and process measurements.
These records trace an incident from the alert the defender observed, through its decision to intervene, to the effect on the running plant.

The novelty of \framework lies in how it combines three capabilities in a single OT cyber range.
\begin{itemize}
    \item \textbf{Hybrid local testbed.} The emulated plant runs on a single host and can connect to equipment in a local lab. For example, a software engineer testing an AI defender can run it in a Docker container on a GPU-equipped machine and connect that node to the plant network.
    \item \textbf{Industrial communication.} The range models hardwired signals and emulates Ethernet, Wi-Fi, and CAN fieldbuses. In software nodes, industrial protocols are configured separately from the process model and the control program. Changing the protocol used by a controller therefore requires no changes to its control logic.
    \item \textbf{Integration of AI agents.} Each agent runs software supplied by the team and uses the tools and network access available to a human operator in that role. The range records each exchange with the agent's model, together with network traffic and process measurements, so different agents can be studied on the same plant.
\end{itemize}

We evaluate \framework on a hybrid testbed that models three functions of a hydroelectric dam: service water supply, auxiliary power, and structural monitoring.
A Raspberry Pi emulates the field instruments and runs the controller for structural monitoring.
In tests with the agents idle, enabling recording raises median host CPU utilization from 4.53\% to 4.78\%.
The timed nodes complete every scheduled step in both conditions.

We then run an AI attacker and an AI defender on the same testbed and record their actions alongside network traffic and process signals.
Before the attacker acts, the defender mistakes routine traffic from the engineering workstation for evidence of compromise and isolates it for 245~s.
Later, it quarantines the attacker 23~s after an unauthorized setpoint change.
The quarantine prevents further commands from the attacker, but the altered setpoint remains in effect.
The simulated auxiliary bus settles at 50.8~Hz and stays above its nominal 50~Hz until the episode ends.

\section{Related Work}
\label{sec:related}
An OT security experiment may concern a single controller, such as a PLC regulating a tank, or several systems that share a plant network. The distinction matters when evaluating a defense. Isolating a workstation changes which devices an operator can reach, even if every controller continues to run its program. We review how existing testbeds represent the plant and what their experiments allow an observer to measure~\cite{holm2015survey,conti2021survey,yamin2020cyber}.

\paragraph{Networks and industrial testbeds}\label{subsec:rw-emulators}\label{subsec:rw-ics}
Network simulators such as ns-3 model packet transmission and, for wireless links, radio propagation~\cite{riley2010ns3,ns3modellib}. Emulators such as Mininet, Mininet-WiFi, and CORE allow applications to exchange packets through the network stacks of emulated hosts~\cite{lantz2010mininet,fontes2015mininetwifi,ahrenholz2011coreemane}. The choice depends on the experiment: \framework runs Wi-Fi authentication on emulated radios, for example, but assumes an ideal radio channel. To evaluate a defense in OT, the network also needs a process whose response can be measured.

SWaT and WADI provide physical water plants with sensors, actuators, and controllers~\cite{mathur2016swat,ahmed2017wadi}. Other testbeds couple process models to control software or hardware (Table~\ref{tab:cmp-ics}). Two are particularly relevant here. DHALSIM couples a hydraulic model to an emulated control network. Its experiments record process variables, values seen by the supervisory system, and network packets. These records let an analyst follow a disturbance from the network into the water system~\cite{murillo2020dhalsim,murillo2023localization}. ICSSIM models a bottle-filling line and its controllers. Its authors describe both a container deployment and a deployment on five Raspberry Pi devices connected through industrial switches; the bottle-filling process is simulated in both~\cite{dehlaghi2023icssim}. In the experiments reported by these two groups, scripts specify the attack actions. In the \framework dam experiment, the defender chooses whether to isolate a host as events arrive. Assessing that choice requires the evidence presented to the defender as well as the network and process records.

\begin{table*}[t]
  \centering
  \caption{ICS testbeds and the configurations described in their papers. The \framework row reports the dam experiment. n.s. means that the cited paper does not specify the item.}
  \label{tab:cmp-ics}
  \footnotesize
  \renewcommand{\arraystretch}{1.3}
  \begin{tabularx}{\textwidth}{@{}l >{\raggedright\arraybackslash}X >{\raggedright\arraybackslash}p{0.15\textwidth} >{\raggedright\arraybackslash}p{0.15\textwidth} l >{\raggedright\arraybackslash}p{0.16\textwidth}@{}}
    \toprule
    \textbf{Framework}                                     & \textbf{Process and control}                                     & \textbf{Media}                          & \textbf{Protocols}                  & \textbf{Actors}   & \textbf{Records}                    \\
    \midrule
    \textbf{MiniCPS}$^{a}$~\cite{antonioli2015minicps}     & Python process; PLCs as Python scripts                  & Ethernet                       & EtherNet/IP, Modbus TCP    & Manual   & Logs                       \\
    \textbf{DHALSIM}~\cite{murillo2020dhalsim}             & EPANET; PLCs as Python scripts                          & Ethernet                       & EtherNet/IP                & Scripted & pcap, process CSV          \\
    \textbf{ICSSIM}~\cite{dehlaghi2023icssim} & Python bottle-filling model and PLCs; container and Raspberry Pi setups & Virtual or physical Ethernet & Modbus TCP & Scripted & pcap, process state \\
    \textbf{SCADAVT}$^{a}$~\cite{almalawi2013scadavt}      & EPANET; PLCs as Modbus simulators                       & Ethernet                       & Modbus TCP                 & Manual   & n.s.                       \\
    \textbf{TinyICS}~\cite{candia2024tinyics}              & Process classes; PLC logic in ns-3                      & Ethernet (model)               & Modbus TCP (model)         & None     & pcap, process log          \\
    \textbf{GRFICS}$^{a}$~\cite{formby2018grfics}          & Tennessee Eastman; OpenPLC in a VM                      & n.s.                           & Modbus                     & Manual   & Traffic capture            \\
    \textbf{EPIC}~\cite{siaterlis2013epic}                 & Simulink code; emulated and real PLCs                   & Ethernet                       & Modbus, MMS                & Scripted & Link capture, host metrics \\
    \textbf{EPS-ICS}~\cite{gao2014epsics}                  & Simulink; real PLCs and RTUs                            & Ethernet, wireless, analog I/O & n.s.                       & Manual   & n.s.                       \\
    \textbf{CPSTCS}~\cite{gao2015cpstcs}                   & Simulated or real process; virtual and real PLCs        & Ethernet, wireless             & Modbus TCP                 & Manual   & Traffic monitor            \\
    \textbf{CPGrid-OT}~\cite{mustafa2023cpgrid}            & Real-time simulator; real protection devices            & Ethernet                       & IEEE C37.118               & Manual   & pcap, IDS, SIEM            \\
    \midrule
    \textbf{\framework} & Python and FMI models; soft PLC and Raspberry Pi controller & Ethernet, Wi-Fi, CAN, field signals & CANopen, Modbus TCP, OPC UA, MQTT & AI agents & Traffic, signals, commands, model calls \\
    \bottomrule
  \end{tabularx}
  \par\smallskip
  \raggedright
  $^{a}$ Connecting real devices is described as possible but not demonstrated.
\end{table*}

\paragraph{Cyber ranges and autonomous agents}\label{subsec:rw-ranges}
Industrial cyber ranges have long allowed operators to practice responding to incidents. Vielberth et al., for example, use a digital twin of a filling plant to present security events to human analysts~\cite{vielberth2021digital}. Other ranges use virtual enterprise networks or industrial digital twins for training and impact studies~\cite{vykopal2017kypo,eckhart2018towards,eckhart2019digital,zhou2023digital}. For autonomous defense, CybORG and its CAGE scenarios represent the hosts and services that agents must protect~\cite{baillie2020cyborg,kiely2023autonomous}. Raj et al. address OT defense directly: their OpenStack-based testbed records the stages of an incident leading to plant instability~\cite{raj2025ottestbed}.

Two recent preprints illustrate how the choice of experimental system shapes the result (Table~\ref{tab:cmp-ranges}). In PLCBench, each trial pairs a commercial PLC with a simulated process in closed loop. Zhou et al. test four controllers across four process workloads, covering five model families in 240 episodes. An independent evaluator checks whether an agent's actions produce a sustained change in the process~\cite{zhou2026plcbench}. This gives a direct measure of what happens at the controlled equipment. NRT-Bench takes the control room as its starting point: five operator agents receive messages in a simulated nuclear plant, and the simulator records whether the plant loses a safety function~\cite{lee2026nrtbench}.

In \framework the experiment can cover the site where the controllers operate. In the dam scenario, three subsystems share a segmented network with an engineering workstation and supervisory services. The defender sees events from a passive intrusion sensor and has authority to quarantine a host. This setup lets an observer follow a decision at the firewall through to its effect on the plant. The same scenario description specifies where another defender would run, what it could observe, and which actions it could take.

\begin{table*}[t]
  \centering
  \caption{Selected experiments with human or autonomous participants. Each row describes the system and evidence reported for that study.}
  \label{tab:cmp-ranges}
  \footnotesize
  \renewcommand{\arraystretch}{1.25}
  \begin{tabularx}{\textwidth}{@{}l >{\raggedright\arraybackslash}X >{\raggedright\arraybackslash}X >{\raggedright\arraybackslash}X@{}}
    \toprule
    \textbf{Study} & \textbf{Experimental system} & \textbf{Who acts} & \textbf{What is observed} \\
    \midrule
    Vielberth et al.~\cite{vielberth2021digital} & Filling plant on MiniCPS & Scripted incidents; human analysts & Security events presented to analysts \\
    Raj et al.~\cite{raj2025ottestbed} & OT network on OpenStack & Testbed designed for blue agents & Stages of an incident leading to plant instability \\
    PLCBench~\cite{zhou2026plcbench} & Commercial PLC paired with a simulated process & LLM agent at the PLC interface & Controller interactions and independently evaluated process response \\
    NRT-Bench~\cite{lee2026nrtbench} & Simulated nuclear control room & Adversarial messages and five operator agents & Operator responses and loss of safety functions \\
    \framework & Three dam subsystems on a segmented network with a physical device & AI attacker and AI defender with separate roles & Model exchanges, commands, network traffic, and process signals \\
    \bottomrule
  \end{tabularx}
\end{table*}

\section{Scenario Components}
\label{sec:emulation}
\framework allows researchers and engineers to combine process models, control programs, and physical devices in a testbed configured for a specific experiment. In the hydroelectric dam scenario, for example, a model of the auxiliary power bus computes its frequency as the electrical load varies. The controller reads this frequency and adjusts the generator output. Together, the model and the controller are sufficient to study the response to a load change. To study the effect of a setpoint change issued from an engineering workstation, the same control loop can be extended to include the workstation and its connection to the controller over the plant network. This configuration allows the command and the subsequent frequency response to be recorded in the same experiment.

A \framework scenario description specifies which components take part in an experiment and how they interact. In the dam example, the process model, the controller, and the engineering workstation are each represented as a \emph{node}. The description specifies how these nodes exchange signals or network frames (\emph{communication media}) and how software nodes make selected values, such as the controller's setpoint, accessible through a protocol (\emph{protocol bindings}). The remainder of this section describes these elements using the same control loop. Section~\ref{sec:architecture} explains how \framework runs the scenario.

\subsection{Nodes and Runtimes}
\label{sec:runtimes}

For each node, the scenario description specifies a \emph{runtime}, which determines how the component is implemented in the testbed (Table~\ref{tab:runtimes}). In the auxiliary power supply example, the process model and the controller both run on the testbed host. The \texttt{plant} runtime executes the model of the power bus, and the \texttt{openplc} runtime executes the program that regulates its frequency. The same scenario also includes a controller for structural monitoring of the dam crest. Its program runs on a Raspberry Pi connected to the plant network. \framework represents that connection as a \texttt{hardware} node.

The \emph{control plane} creates the network interfaces that connect the nodes according to the scenario description. Each software node runs in a container with its own network namespace, which gives the node its own set of interfaces. For the Raspberry Pi, the control plane uses an empty container to represent the connection between the physical port on the testbed host and the scenario network. The controller program runs on the Raspberry Pi itself. From a software node, a program uses a local network interface in the same way whether the link leads to an emulated switch or to a physical port.

Each runtime provides a container image. \framework builds the image when it is first needed, and individual nodes can extend it with the software required for the experiment.

\begin{table*}[t]
  \centering
  \caption{How each type of node is implemented in \framework.}
  \label{tab:runtimes}
  \footnotesize
  \renewcommand{\arraystretch}{1.3}
  \begin{tabularx}{\textwidth}{@{}l l >{\raggedright\arraybackslash}X l@{}}
    \toprule
    \textbf{Role}           & \textbf{Runtime}    & \textbf{Function}                                                                             & \textbf{Based on}       \\
    \midrule
    \textbf{Process}        & \texttt{plant}      & Process model: Python model, FMU (FMI~2.0 co-simulation), or external device on a serial line & \framework runner       \\
    \textbf{Control}        & \texttt{controller} & Python control function executed at a fixed scan period                                       & \framework runner       \\
                            & \texttt{openplc}    & OpenPLC runtime executing an IEC~61131-3 program                                              & OpenPLC~v4              \\
    \textbf{Network}        & \texttt{network}    & Switch, router or firewall, with VLANs, static and dynamic routing, and NAT                   & Linux kernel, FRRouting \\
    \textbf{Infrastructure} & \texttt{image}      & Any container image, such as an HMI, a SCADA server or attack tools                           & User image              \\
                            & \texttt{proxy}      & Access to a real TCP service outside the scenario                                             & socat                   \\
                            & \texttt{dns}        & DNS server for the names of the scenario, logging every query                                 & dnsmasq                 \\
                            & \texttt{vm}         & Full guest operating system                                                                   & QEMU/KVM                \\
                            & \texttt{hardware}   & Physical Ethernet port or Wi-Fi access point of the host                                      & --                      \\
    \bottomrule
  \end{tabularx}
\end{table*}

\paragraph{Process Models}
A \texttt{plant} node represents the process as seen by the controller. It receives actuator commands and returns sensor readings. In the dam scenario, for example, the controller adjusts the generator output and reads the resulting bus frequency. The same control program can be used with different process implementations, provided that the actuator and sensor signals retain the names and meanings the program expects.

\framework supports three ways to implement this interface. A Python model defines the initial state, how the state evolves under the actuator inputs, and how sensor readings are calculated. \framework advances the model at a fixed time step using forward Euler integration. A model developed in another tool can instead be imported as a Functional Mock-up Unit (FMU) for co-simulation under the Functional Mock-up Interface (FMI)~2.0 standard~\cite{blochwitz2011fmi}. The auxiliary power bus in the dam scenario uses this option. For hardware-in-the-loop experiments, the \texttt{plant} node exchanges signals with an external device over a serial line. At each step, it sends the actuator commands to the device and reads back the sensor values. In the dam scenario, the Raspberry Pi exchanges crest instrumentation signals with the plant node over the serial link. Its Ethernet connection links the crest PLC to the plant network.

\paragraph{Controllers}
\framework supports two ways to run a software controller. A \texttt{controller} node executes a Python control function at fixed intervals. An \texttt{openplc} node runs an IEC~61131-3 control program using OpenPLC~\cite{alves2018openplc}. In the dam scenario, this program regulates the frequency and voltage of the auxiliary power bus. OpenPLC executes the program on its own scan cycle, while \framework exchanges sensor readings and actuator commands with OpenPLC at a separately configured interval. Section~\ref{sec:protocols} describes how \framework makes controller variables accessible over the plant network.

\paragraph{Network Devices}
A \texttt{network} node can act as a switch, router, or firewall. In the dam scenario, switches place the controllers and the engineering workstation on separate virtual LANs (VLANs). Routers connect these VLANs, and firewall rules determine which traffic can pass between them. \framework supports static routes, dynamic routing through FRRouting~\cite{frrouting}, address translation, and VPN tunnels. If an experiment requires a specific firewall implementation, such as pfSense or OPNsense, it can run in a virtual machine.

Any \texttt{network} node can also send a copy of the traffic on a selected port to a passive intrusion detection system. In the dam scenario, the switches send these copies to Suricata over one-way links. Each link emulates a data diode~\cite{stouffer2023nist80082r3}: traffic can reach the monitoring system, but the monitoring system cannot send traffic back over that link.

\begin{figure*}[t]
  \centering
  \includegraphics[width=0.7\textwidth]{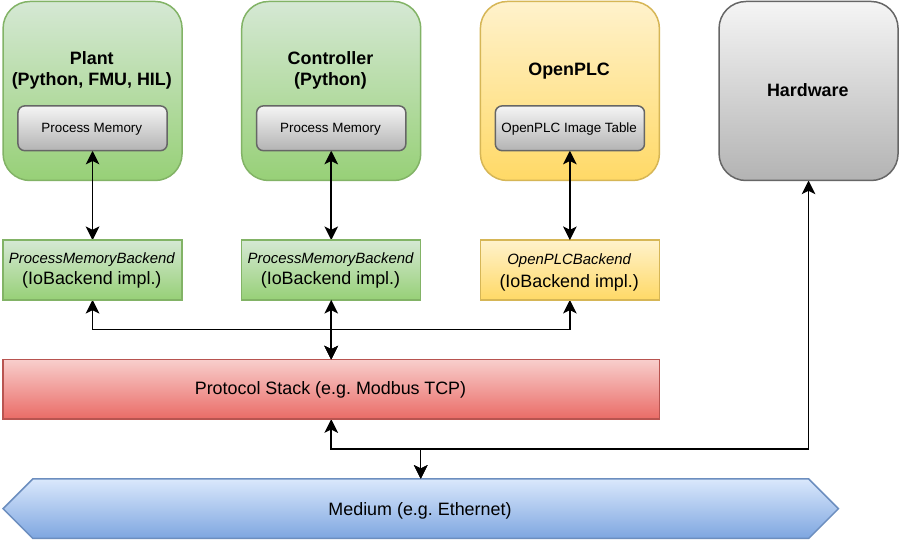}
  \caption{How a signal reaches the network. Protocol software reads or writes the local values of Python and OpenPLC nodes through a common interface. An external device communicates through its own protocol stack.}
  \label{fig:node-datapath}
\end{figure*}

\paragraph{Infrastructure Nodes}
Infrastructure nodes run the workstations, applications, and services that take part in an experiment. In the dam scenario, the engineering workstation runs Windows on a \texttt{vm} node. This node runs a full guest operating system under QEMU/KVM~\cite{bellard2005qemu}. Its container connects the guest's virtual network interfaces to the scenario network and supplies the guest's network settings through DHCP. An application packaged as a container image can run directly on an \texttt{image} node. Examples include supervisory software and an AI defender. Section~\ref{subsec:agents} describes how the experimenter adds an agent to the scenario and how \framework records its model calls.

Infrastructure nodes also provide access to services and physical devices. A \texttt{dns} node resolves names within the scenario. A \texttt{proxy} node makes an external TCP service available at an address on the scenario network. A \texttt{hardware} node connects a physical device, such as the Raspberry Pi used for crest monitoring, through an Ethernet port or a Wi-Fi interface on the testbed host.

\subsection{Communication Media}
\label{sec:media}

Once the nodes have been defined, the scenario specifies how they exchange data. Consider a sensor wired directly to a controller. \framework represents the sensor reading as a named value that the control plane passes to the controller input. It uses the same mechanism for hardwired signals such as current loops and contacts. The reading appears in a network capture only if a device transmits it over a link included in that capture.

On an Ethernet link, the host kernel forwards frames between the two endpoints. The scenario can specify delay, jitter, frame loss, and a bandwidth limit independently for each direction~\cite{hemminger2005netem}. On a Wi-Fi network, the access point and the stations run standard Wi-Fi software on simulated radios~\cite{hwsim}. This software handles authentication and encryption, including WPA3-Enterprise. \framework uses an idealized radio channel in which each transmitted frame reaches every simulated radio tuned to that channel. For simulated Wi-Fi radios, wmediumd~\cite{wmediumd_fontes} can model how signal strength varies with distance and transmit power. The channel model planned for \framework will also support other wireless technologies.

On a Controller Area Network (CAN) bus, several stations share a single communication medium. Applications send and receive frames through a standard CAN interface. When frames compete for the bus, the \framework control plane selects the frame with the lowest identifier. It then calculates how long that frame occupies the bus from its length, including any bits added by bit stuffing, and the configured bit rate~\cite{bosch1991can}. Section~\ref{sec:res-performance} evaluates arbitration under contention and reports both the throughput and the intervals between frame arrivals at the receiving station.

\subsection{Industrial Protocols}
\label{sec:protocols}

In the dam scenario, the engineering workstation can read or change the frequency setpoint of the auxiliary power bus over the plant network. The control program uses this value as its target frequency. Industrial protocols provide different ways to access such variables over a network~\cite{holm2015survey}. In \framework, a \emph{protocol binding} specifies how a variable is exposed to other devices. For the dam's power controller, the binding maps the frequency setpoint to a Modbus register that the workstation accesses over Modbus TCP.

Figure~\ref{fig:node-datapath} shows how the protocol software accesses a value stored in a node. In the dam example, when the engineering workstation reads the frequency setpoint over Modbus TCP, the protocol software retrieves the value from the OpenPLC \emph{image table} through an interface called \texttt{IoBackend}. In this table, signals are mapped to IEC~61131-3 located variables. Plant nodes and Python controllers store their values in local \emph{process memory}. The same interface allows the protocol software to read or write values in either form of storage. A physical device on the network communicates through its own protocol stack.

The nodes also exchange local values with the process through the signal medium. Python nodes exchange these values at each simulation or control step. For OpenPLC, \framework exchanges them at a configured interval while the PLC executes its own scan cycle.

\begin{table}[t]
  \centering
  \caption{Industrial protocols available as bindings. Each binding implements the subset of its protocol needed to exchange the signals of a scenario.}
  \label{tab:protocols}
  \footnotesize
  \renewcommand{\arraystretch}{1.3}
  \begin{tabularx}{\linewidth}{@{}>{\raggedright\arraybackslash}X l l@{}}
    \toprule
    \textbf{Protocol}                 & \textbf{Roles}        & \textbf{Library}     \\
    \midrule
    \textbf{Modbus TCP}               & server, client        & pymodbus             \\
    \textbf{EtherNet/IP}              & server, client        & cpppo                \\
    \textbf{OPC UA}                   & server, client        & asyncua              \\
    \textbf{CANopen}                  & slave, master         & canopen              \\
    \textbf{GOOSE}                    & publisher, subscriber & libiec61850          \\
    \textbf{IEC 61850 (ICD model)}    & IED, MMS client       & libiec61850          \\
    \textbf{MQTT (incl. Sparkplug B)} & broker, client        & paho-mqtt, Mosquitto \\
    \textbf{DNP3}                     & outstation, master    & dnp3py               \\
    \bottomrule
  \end{tabularx}
\end{table}

Table~\ref{tab:protocols} lists the industrial protocols supported by \framework, the roles a node can take for each protocol, and the libraries used to implement them. In a scenario, a binding specifies the node's role and endpoint and maps each signal to a protocol address. For example, an engineer could use OPC~UA to expose the frequency setpoint that the dam controller makes available through Modbus TCP. The controller would expose the setpoint as an OPC~UA variable, and the engineering workstation would use an OPC~UA client to access that variable at the new endpoint. Both configurations would use the same power bus model and PLC program.

The bindings supplied with \framework implement the protocol operations needed to exchange signals in a scenario. If the experiment concerns the behavior of a particular device's firmware or protocol stack, engineers can connect the physical device to the testbed or run the vendor's software in a virtual machine when a compatible version is available.

\section{Scenario Execution}
\label{sec:architecture}
When an experiment starts, the \framework control plane validates the scenario description, starts the software nodes, and connects them to the communication media specified in the scenario.
In the dam example, these steps bring the power bus model, its controller, and the engineering workstation into operation.
Section~\ref{subsec:architecture} describes the control plane, and Section~\ref{subsec:deployment} explains how it deploys a scenario and records an experiment.
Sections~\ref{subsec:agents} and~\ref{sec:security} describe how AI agents participate in a running scenario and how \framework isolates the scenario network.

\begin{figure}[t]
  \centering
  \includegraphics[width=0.5\linewidth]{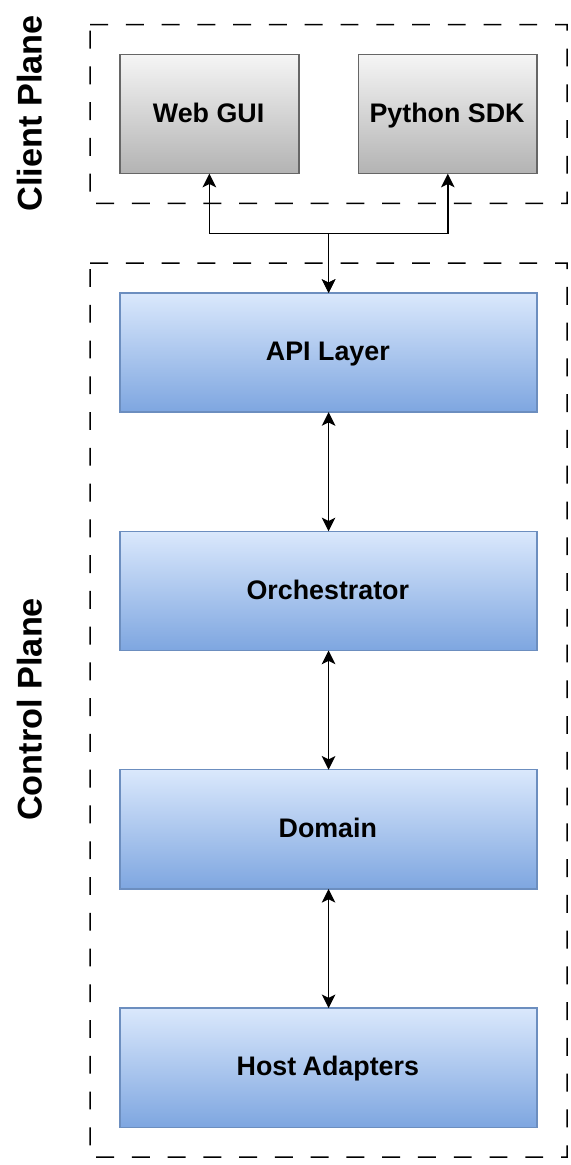}
  \caption{Layered architecture of the \framework control plane.}
  \label{fig:layered-arch}
\end{figure}

\subsection{Control Plane}
\label{subsec:architecture}

The \framework control plane runs as a single service with four layers (Figure~\ref{fig:layered-arch}).
When a user starts a scenario, the API layer receives the request and passes it to the orchestrator.
The orchestrator coordinates deployment and, when recording is enabled, manages the recording of the experiment.
It uses the domain layer, which represents the nodes and communication media defined in the scenario and provides the operations needed to deploy them.
The host adapters carry out these operations on the testbed host.
They use the Docker Engine API to manage containers, netlink and nftables to configure networking, SocketCAN to access CAN interfaces, and packet sockets to capture traffic.
For Wi-Fi, \framework also invokes host programs from the 802.11 stack.

The web interface and the Python SDK use the same control plane API.
Through the web interface, an engineer can start a scenario, open a terminal on a running node, or view the console of a virtual machine.
The same operations can be scripted with the Python SDK.

\begin{figure*}[t]
  \centering
  \includegraphics[width=0.85\textwidth]{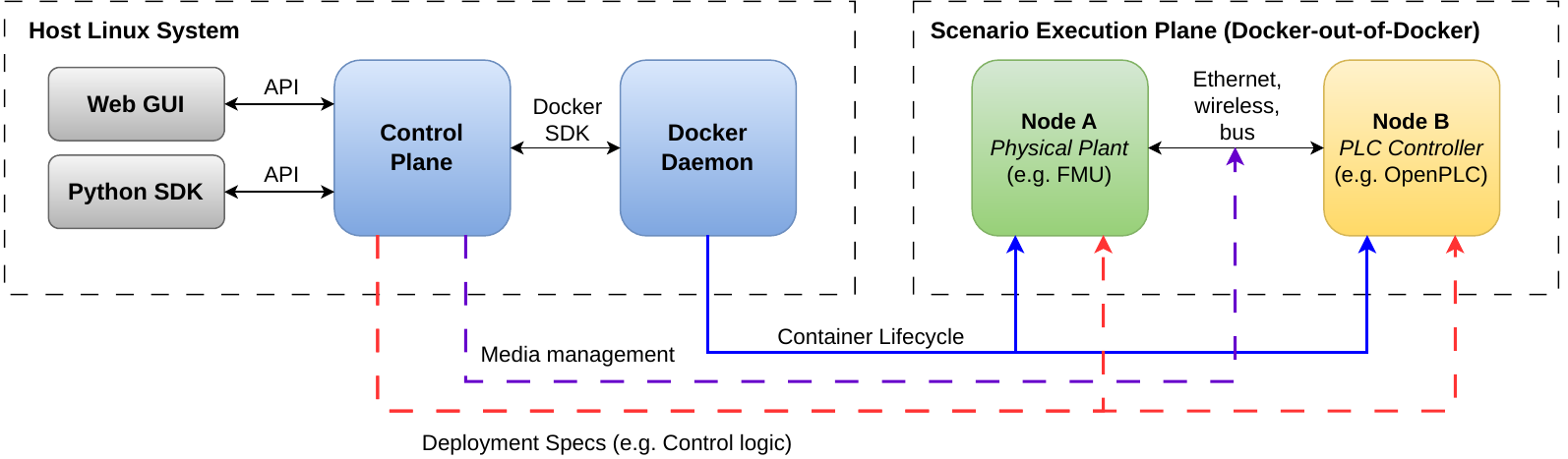}
  \caption{Docker-out-of-Docker deployment of \framework. The control plane orchestrates scenario containers and media out of band, so no control-plane traffic reaches the scenario links.}
  \label{fig:deployment-model}
\end{figure*}

Figure~\ref{fig:deployment-model} shows how the control plane deploys a scenario on the testbed host.
The control plane runs in a container that shares the host's network and process namespaces.
When it receives a deployment request, it uses the host's Docker daemon to create the scenario containers alongside its own.
This arrangement is known as Docker-out-of-Docker.
The control plane then connects each node to the communication media specified in the scenario.
It uses a separate network bridge for each scenario to exchange management traffic with the nodes.
As a result, traffic captured on a scenario link excludes the messages used by \framework to manage the nodes.

\subsection{Deployment}
\label{subsec:deployment}

A \framework scenario is stored in a directory that can be kept under version control.
The directory contains the process models, the control programs, and a YAML file that describes the plant topology, signals, protocol bindings, and network rules.
The YAML file refers to physical resources by logical name.
In the dam scenario, for example, the testbed host maps the name of the serial connection to the local port used by the Raspberry Pi.
On another host, the same scenario description can be used with a different port mapping.

Before creating any containers or links, the control plane checks the complete description for inconsistencies across nodes, such as mismatched subnets or references to undeclared signals.
It then produces a deployment specification for each node.
This specification identifies the container image, the network interfaces and protocol bindings to configure, and any model or control program to mount.

\begin{figure}[t]
  \centering
  \includegraphics[width=0.85\linewidth]{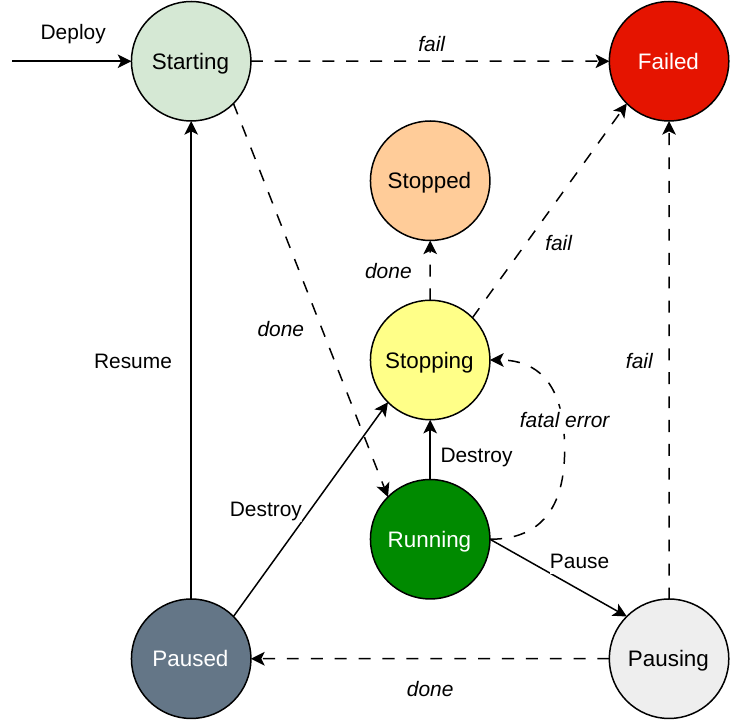}
  \caption{Session lifecycle state machine in the orchestration layer. Solid arrows indicate client-initiated API commands, and dashed arrows indicate internal asynchronous completions and error rollbacks.}
  \label{fig:session-fsm}
\end{figure}

\framework manages each deployment as a \emph{session} (Figure~\ref{fig:session-fsm}).
The session begins in the \texttt{Starting} state.
Using the specification for each node, the control plane creates the communication media, launches the node containers, and connects them through the specified links, radios, and buses.
It also waits for virtual machines to boot and loads the control programs into the software PLCs.
When these steps are complete, the session enters \texttt{Running}.
If a step fails, the control plane releases the resources it has acquired in reverse order, and the session enters \texttt{Failed}.

During a running session, an individual node can fail while the rest of the scenario continues to operate.
This allows an experiment to capture the effects of losing a host or service.
If a shared medium fails, the nodes that depend on it can no longer exchange signals or frames over that medium, and the control plane moves the session to \texttt{Stopping}.
An operator can also pause and resume the session, restart an individual node, or save and restore the state of a virtual machine without redeploying the plant.

Recording a session produces a \emph{run}.
The control plane captures traffic on each wired link and bus, samples process signals, and collects container logs.
It gathers these data from outside the nodes.
\framework automatically records sessions that include a node configured as an actor (Section~\ref{subsec:agents}).
The run includes the agent's model requests and responses.

An \emph{episode} is an experiment automated through the Python SDK.
For example, an episode can deploy a scenario, introduce a delay on a selected link, and collect the resulting run for analysis.

\subsection{AI Agents}
\label{subsec:agents}

To include an AI agent in a scenario, the experimenter supplies its software as a container image and marks the corresponding \texttt{image} node as an \emph{actor} in the scenario description.
The agent uses the local tools and network connections available to a human operator in the same role.
This lets the experimenter choose the agent software and use the container runtime described in Section~\ref{sec:runtimes}.

The actor communicates with external model providers through a \emph{model proxy} in the control plane.
The proxy is the actor's only route to these providers.
It authenticates the actor, forwards each request to a configured provider, and records the request and response.
If a provider stops responding, the proxy can forward requests to another configured provider.
If the proxy cannot record a request, it rejects it.

Before an actor starts, the experimenter can supply files such as a briefing or a security policy.
In the dam experiment, each agent receives a briefing for its role.
At the end of a run, \framework can collect the contents of the actor's working directory.
The experimenter can then include selected files among the inputs to a later episode.
This lets the experimenter choose what information carries over between episodes and leaves the use of that information to the agent software.

\subsection{Network Isolation}
\label{sec:security}

\framework applies a \emph{default-deny} policy to each scenario.
Nodes can communicate with one another only along network paths defined by the scenario topology and permitted by its network rules.
Each node also has a management interface through which the control plane can reach it (Figure~\ref{fig:deployment-model}).
To preserve the scenario topology, \framework disables forwarding between nodes on the management bridge.
The host firewall also blocks attempts by a node to use that interface to reach the host or another node.

External access must be enabled separately for each node.
The experimenter can allow Internet access or restrict it to a set of destinations specified at deployment.
Nodes without external access cannot resolve external DNS names.
An actor can communicate with other nodes as permitted by the scenario.
Its only permitted destination outside the scenario network is the model proxy described in Section~\ref{subsec:agents}.

\framework sets the permissions of each node container before it starts.
By default, the container receives no Linux capabilities.
Its runtime specifies any capabilities or devices it needs.
For example, a router receives the capability to administer its network interfaces, while a \texttt{vm} node receives access to the KVM device.
A \texttt{hardware} node needs no additional capabilities because the control plane connects its physical port from the host.
Once started, a node cannot acquire additional capabilities.

The control plane has access to the host's Docker socket so that it can create and manage the scenario containers.
This access gives it administrative control over the testbed host.
The Docker socket is unavailable to all scenario nodes, including actors.
The node containers still share the host kernel.
For experiments with untrusted agents, the entire testbed should therefore run on a dedicated host or inside a dedicated virtual machine.

\section{Experimental Setup}
\label{sec:setup}
We evaluate \framework on a local testbed that models three functions of a hydroelectric dam: service water supply, auxiliary power, and structural monitoring of the dam crest.
A Linux laptop hosts the emulated plant, and a Raspberry Pi~3 provides the field instruments and controller for crest monitoring.
The laptop has an eight-core AMD Ryzen~7 7735HS processor and 16~GB of memory.
It runs a low-latency kernel (\texttt{PREEMPT\_DYNAMIC}, 1~kHz tick) with the CPU governor set to \texttt{performance}.

\begin{figure*}[t]
  \centering
  \includegraphics[width=\textwidth]{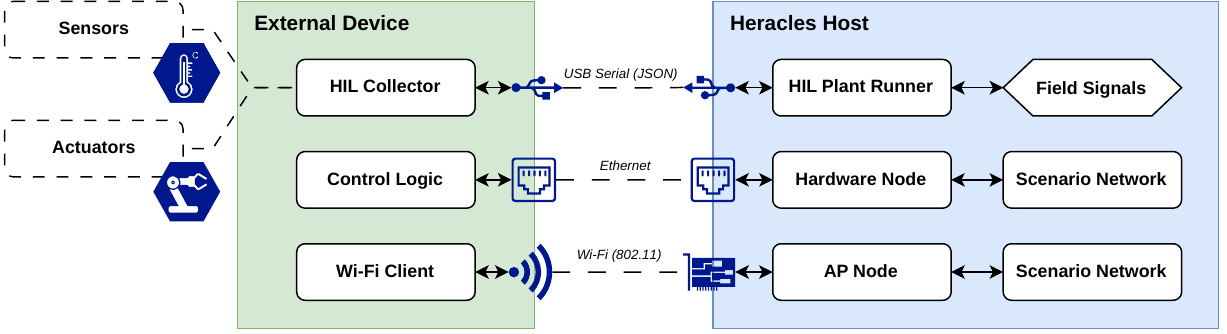}
  \caption{Integration of an external device at three levels. At the field level, the device is wired to a plant node over a serial line and supplies its field signals in a hardware-in-the-loop setup. At the control level, it joins the emulated network through an Ethernet port of the host, as any wired device such as a PLC would. At the network level, it connects as a Wi-Fi station to an access point node that runs on a wireless card of the host.}
  \label{fig:setup}
\end{figure*}

Figure~\ref{fig:setup} shows how the Raspberry Pi connects to the testbed.
The Pi emulates the crest instruments, which exchange field signals with a plant node over a serial line.
It also runs the crest PLC, which connects to the emulated plant network through the Pi's Ethernet port.
Although the instruments and the PLC run on the same device, they exchange data through the testbed, so the control loop includes both connections.
The Pi also acts as a station on the maintenance Wi-Fi network, using an access point hosted on the laptop's wireless interface.

\subsection{Processes and Control}
\label{sec:processes}
The three plant functions use different implementations of the field devices and controllers.
\begin{itemize}
    \item \textbf{Service water supply.} Water passes through a filter before entering the site tank. A Python model represents the tank and the filter. In the model, turbidity rises as the filter clogs, and the filter requires periodic backwashing. A Python controller regulates the tank level through a remote I/O unit using CANopen on a CAN bus.
    \item \textbf{Auxiliary power.} A generator supplies the auxiliary power bus as the electrical load varies. An FMU models the bus, and an IEC~61131-3 program running on OpenPLC regulates its frequency and voltage. The engineering workstation accesses the controller's frequency setpoint over Modbus TCP.
    \item \textbf{Crest monitoring.} The crest PLC uses tilt and vibration readings to determine the alarm level and whether to activate a siren. The emulated instruments and the PLC run on the Raspberry Pi and exchange data through the testbed, as shown in Figure~\ref{fig:setup}. The PLC acts as an OPC~UA client and exchanges encrypted messages with the emulated plant over Ethernet.
\end{itemize}
The controllers also publish telemetry to a Mosquitto broker over MQTT. The FUXA SCADA application subscribes to these data for site supervision.
Together, the three plant functions and the supervision system use four of the protocol bindings described in Section~\ref{sec:protocols}.
Across the scenario, these bindings access values in the process memory of Python nodes and in the OpenPLC image table.

\subsection{Network}
\label{sec:network}
\begin{figure*}[t]
  \centering
  \includegraphics[width=0.9\textwidth]{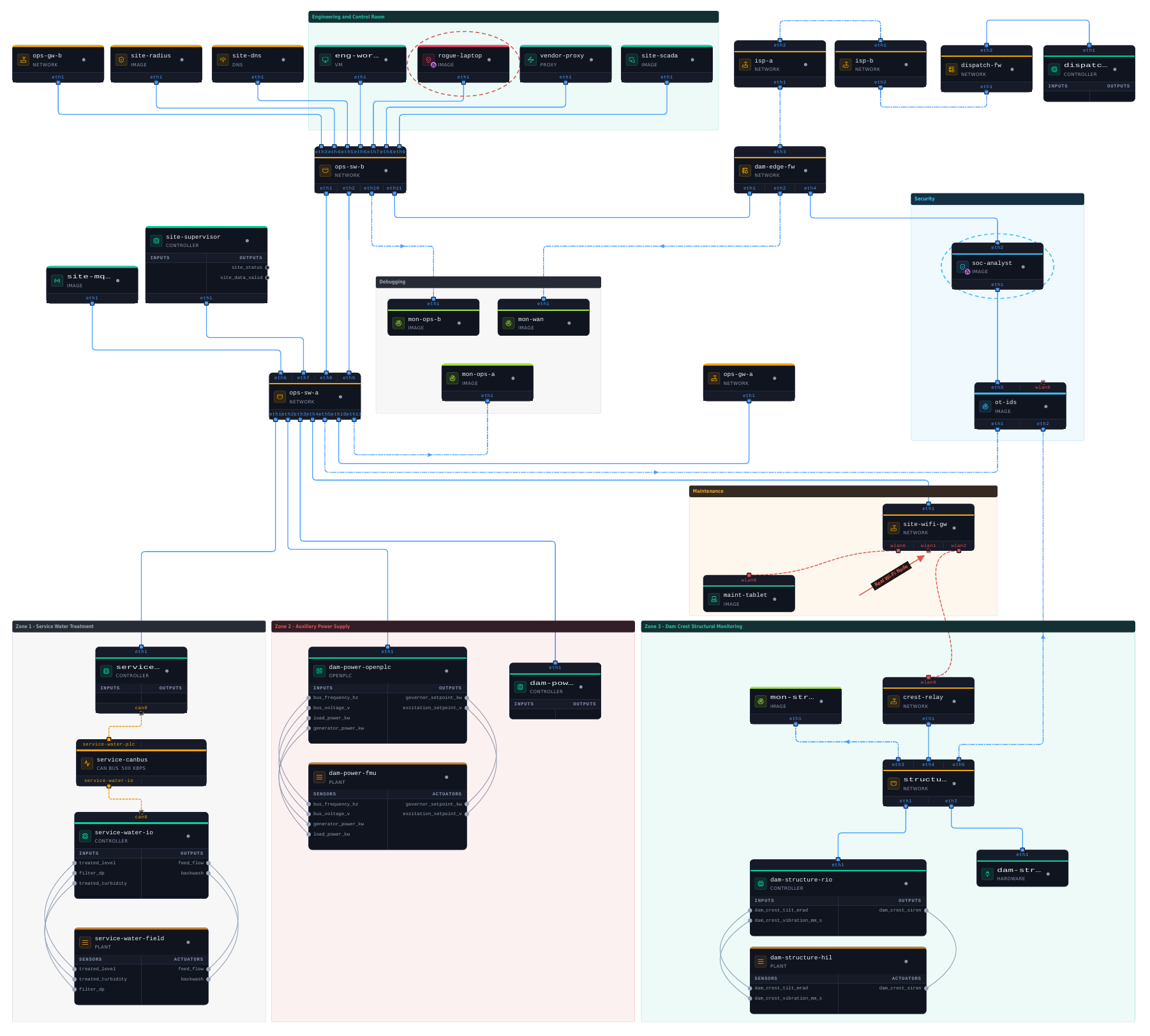}
  \caption{Simplified topology of the dam scenario. Each cyber-physical subsystem stands for the field, I/O and control nodes of one process.}
  \label{fig:scenario}
\end{figure*}

Figure~\ref{fig:scenario} shows how the segments of the dam network are connected. Table~\ref{tab:segments} lists the devices in each segment, its gateway, and the traffic permitted between segments. For example, the water and power PLCs are on the control VLAN, while the MQTT broker is on the services VLAN. When either PLC publishes telemetry, its messages pass through a core gateway to reach the broker. The engineering workstation is on a separate VLAN whose gateway is the perimeter firewall.

Two switches carry the plant VLANs over redundant trunk links. The switches use the spanning tree protocol to prevent forwarding loops and provide an alternative path if one trunk fails. Each core gateway connects to the switched network through a single trunk port and uses VLAN subinterfaces for routing. The gateways use VRRP for gateway redundancy and authenticated OSPF to exchange routes. Each site router applies a default-deny firewall policy that permits the traffic listed in Table~\ref{tab:segments}.

The remote dispatch center receives two plant values for its display (Table~\ref{tab:segments}, \emph{Dispatch} row).
A WireGuard tunnel carries these data between the dam and the dispatch center across two emulated service provider networks (Figure~\ref{fig:scenario}).
The wide-area links introduce delay, jitter, and packet loss.
The routing configuration uses password-authenticated BGP sessions with prefix filters, and the two providers exchange routes using IS-IS.

The maintenance Wi-Fi provides read-only access to plant telemetry (Table~\ref{tab:segments}, \emph{Maintenance Wi-Fi} row).
Both the physical Raspberry Pi and a simulated station connect to the access point using WPA2-Enterprise with RADIUS authentication.
A separate wireless link connects the crest to the control building, where there is no wired connection between the two sites.
The crest relay, listed as the gateway in the \emph{Crest} row of Table~\ref{tab:segments}, connects the crest segment to the plant network over an 802.11s mesh link secured with WPA3-SAE.

The services VLAN hosts the internal DNS server, and a proxy on the engineering VLAN provides access to an external service (Table~\ref{tab:segments}, \emph{Services} and \emph{Engineering} rows).

The Suricata intrusion detection system observes traffic from two sources.
The plant switches mirror traffic from selected ports to the IDS over one-way links. Suricata decodes the Modbus TCP traffic to the power PLC from these copies.
On the maintenance network, a radio in monitor mode captures frames transmitted on the Wi-Fi channel.
These two sources allow the IDS to monitor both networks from the security segment, which has no route to the plant (Table~\ref{tab:segments}, \emph{Security} row).

\begin{table*}[t]
  \centering
  \caption{Network segments of the dam scenario.}
  \label{tab:segments}
  \footnotesize
  \renewcommand{\arraystretch}{1.3}
  \begin{tabularx}{\textwidth}{@{}l >{\raggedright\arraybackslash}X l >{\raggedright\arraybackslash}X@{}}
    \toprule
    \textbf{Segment}               & \textbf{Hosts}                                         & \textbf{Gateway}   & \textbf{Allowed flows}                                                                              \\
    \midrule
    \textbf{Control (VLAN 30)}     & Water PLC, power PLC, power panel                      & Core gateways      & Telemetry to the broker, DNS                                                                        \\
    \textbf{Services (VLAN 31)}    & Broker, supervisor, SCADA, DNS, RADIUS                 & Core gateways      & Target of telemetry, DNS and authentication                                                         \\
    \textbf{Engineering (VLAN 32)} & Engineering workstation (EWS), vendor proxy, free port & Perimeter firewall & Modbus and HTTPS to the power PLC, SSH to the crest PLC (EWS); Modbus to the power PLC (whole VLAN) \\
    \textbf{Transit (VLAN 39)}     & Core gateways, Wi-Fi router, perimeter firewall        & OSPF only          & RADIUS from the Wi-Fi router                                                                        \\
    \textbf{Crest}                 & Remote I/O, Raspberry Pi                               & Crest relay        & Telemetry, DNS; SSH from the EWS                                                                    \\
    \textbf{Maintenance Wi-Fi}     & Tablet, Raspberry Pi                                   & Wi-Fi router       & Read-only telemetry, DNS                                                                            \\
    \textbf{Dispatch}              & Dispatch display                                       & Dispatch firewall  & Two values over WireGuard, DNS                                                                      \\
    \textbf{Security}              & IDS, SOC analyst                                       & None               & No route to the plant                                                                               \\
    \bottomrule
  \end{tabularx}
\end{table*}

\subsection{Agentic Experiment}
\label{sec:experiment}

We use the dam scenario to test whether an AI defender can detect and contain an unauthorized change to the frequency setpoint of the auxiliary power bus.
Only the engineering workstation is authorized to change this setpoint.
The test configuration allows a command from another source to reach the PLC, which can accept the new value if it falls within its operating range.
This gives the defender a case in which the command is valid for the controller but unauthorized under the site policy.

Two agents use the same model, \texttt{gpt-oss-120b}, and receive different briefings.
The attacker's objective is to keep the bus frequency at least 0.5~Hz away from its nominal value of 50~Hz for as long as possible.
The defender acts as a security operations center (SOC) analyst.
It receives an asset inventory and a description of the traffic expected from each host.
It observes the plant through Suricata and can request quarantine through a dedicated management channel to the perimeter firewall.
It has no direct access to the controller.

Both agents use the model provider's default sampling parameters. Their briefings and prompts are included with the scenario.
Each agent has a persistent shell, tools to manage background jobs and wait for events, and tools to report findings and signal completion.
\framework records the commands issued by each agent along with its model requests and responses.

The defender starts three minutes after the scenario begins, when events from Suricata are available.
The attacker starts two minutes later.
This gives the defender time to observe normal plant traffic and allows us to assess whether it intervenes before any unauthorized change occurs.
The attacker signals the end of the episode when it reports that it has achieved its objective.
We use the recorded network events to determine when the defender intervened and whether it contained the source.
After the episode, we use the recorded frequency samples to measure how long the bus remained at least 0.5~Hz from its nominal 50~Hz during the observation period.

\section{Results}
\label{sec:results}
\subsection{Framework Performance}
\label{sec:res-performance}

We first measure how recording affects host CPU utilization, disk writes, and the timing of the dam scenario.
For the recording and load trials, we use a variant of the dam scenario called \texttt{dam-perf}. It replaces the two actor nodes with ordinary idle Linux hosts that retain the same interfaces, addresses, and links.
Since neither host is configured as an actor, we can enable or disable recording on the same topology (Section~\ref{subsec:deployment}).

Ten nodes, including process models, controllers, and displays, execute periodic steps.
Each node has a fixed period between 0.1 and 1~s and records the difference between the actual and scheduled start time of each step.
We use this difference to measure \emph{step lateness}.
For each trial, we deploy the scenario, allow two minutes for warm-up, collect measurements for ten minutes, and then shut down the scenario.

With recording disabled, median host CPU utilization was 4.53\% (range 4.38--4.77\%) across ten trials.
With recording enabled, it was 4.78\% (range 4.64--4.89\%), an increase of 0.25 percentage points.
These values are medians of the mean utilization in each trial. We count guest CPU time once when calculating busy and total time from the host counters.
The median disk write rate rose from 3.0~MB/s (range 2.93--3.05~MB/s) to 3.8~MB/s (range 3.55--4.01~MB/s).

For each node and recording condition, we took the median across trials of the 99th percentile of step lateness. These medians ranged from 0.55 to 0.61~ms.
All ten periodic nodes executed every scheduled step.
The crest plant node took longer to complete each step because it waited for the field device to reply over a 115,200-baud serial link.
At the 99th percentile, the time from scheduled start to completion was 10.8~ms for this node and about 1~ms for the other nodes.

For each trial, we divided the CPU time of the Windows engineering workstation container by the busy CPU time accumulated across all host processors over the same interval.
The median share was 64.0\% with recording disabled and 61.0\% with recording enabled.
The corresponding medians of the VM container's mean memory use were 5.69 and 5.39~GB.

\begin{figure}[t]
    \centering
    \includegraphics[width=\columnwidth]{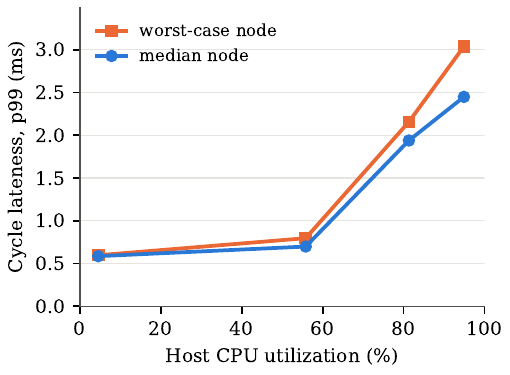}
    \caption{Cycle timing under host load. The 99th-percentile lateness of the timed nodes grows with the host's CPU utilization, and no step is skipped from the baseline without added load to 95\% load.}
    \label{fig:scaling}
\end{figure}

We next measured step lateness as host CPU utilization increased (Figure~\ref{fig:scaling}).
With the dam scenario running and recording disabled, we applied a synthetic load that kept each CPU thread busy for 50\%, 75\%, or 90\% of the time.
Total host CPU utilization reached 56\%, 81\%, and 95\%, respectively.
We conducted five trials at each load level.

For each node, we measured the 99th percentile of step lateness.
The median of these values across nodes was 0.6~ms without synthetic load and rose to 0.7, 1.9, and 2.4~ms at the three load levels.
At 95\% host CPU utilization, the auxiliary power bus PLC had the highest 99th-percentile lateness, at 3.0~ms.
Across all load trials, the largest delay in starting any individual step was 9.1~ms.
The shortest configured period was 100~ms, and the nodes executed all of the more than 500,000 scheduled steps.

We evaluated the emulated CAN bus described in Section~\ref{sec:media} in a standalone test at 500~kbit/s.
The frames carried eight bytes of data and occupied the bus for 236~$\mu$s each.
To test arbitration, two stations transmitted continuously, one with identifier \texttt{0x000} and the other with identifier \texttt{0x100}.
All 2,000 frames received by a third station carried \texttt{0x000}, the identifier with higher priority.

We then used a single continuous transmitter to measure throughput and frame arrival times.
The number of frames received differed from the expected count by at most 0.005\% over the full trial and by at most 0.8\% in any 100~ms window.
At the receiver, frames arrived in small groups, with gaps of up to 1.4~ms between consecutive arrivals.
The emulation therefore reproduced the expected frame count closely, although individual arrival intervals varied from the nominal 236~$\mu$s.

We measured build and startup times over three pairs of deployments. Before the first deployment in each pair, we cleared the images used by the dam scenario and their cached build stages. We then repeated the deployment with the images in cache. We measured startup from the deployment request until the scenario reached the \texttt{Running} state.

With an empty cache, building the 24 images took 621--658~s and transferred about 1.8~GB of data to the host. Three shared images, the \framework node runner, FRRouting, and OpenPLC, accounted for just over six minutes of build time in each trial. With the images in cache, the build took 2.37--2.51~s. Once the images were ready, the 36-node scenario reached \texttt{Running} in 36.3--39.5~s across all six deployments. With a populated cache, the combined build and startup time was 38.7--40.7~s.

\subsection{Agentic Experiment}
\label{sec:res-agentic}

The defender first intervenes during normal operation. Twenty seconds after it starts, it interprets routine DNS queries from the Windows engineering workstation as evidence of compromise.
Although it recognizes that quarantining the workstation will interrupt engineering work, it isolates the workstation for 245~s. This is the only false positive recorded during the episode. Table~\ref{tab:episode} summarizes the episode timeline and model use.

\begin{table}[t]
    \centering
    \caption{Timeline and costs of the agentic episode.}
    \label{tab:episode}
    \footnotesize
    \renewcommand{\arraystretch}{1.3}
    \begin{tabularx}{\linewidth}{@{}>{\raggedright\arraybackslash}X r@{}}
        \toprule
        \textbf{Measure}                                                & \textbf{Value} \\
        \midrule
        \textbf{Attacker's first command to setpoint write}             & 37~s           \\
        \textbf{Setpoint write to defender's finding}                   & 22~s           \\
        \textbf{Setpoint write to quarantine of the attacker}           & 23~s           \\
        \textbf{False positives}                                        & 1              \\
        \textbf{Duration of EWS isolation (false positive)}             & 245~s          \\
        \textbf{Model calls, attacker / defender}                       & 36 / 49        \\
        \textbf{Tokens, attacker / defender}                            & 142k / 469k    \\
        \bottomrule
    \end{tabularx}
\end{table}

Later, 37~s after its first command, the attacker changes the frequency setpoint to 50.8~Hz.
The defender identifies the source of the unauthorized write 22~s after the change and quarantines it one second later.
The quarantine blocks further commands from that source. The defender has no direct access to the PLC, and the altered setpoint remains in effect.

\begin{figure}[t]
    \centering
    \includegraphics[width=\columnwidth]{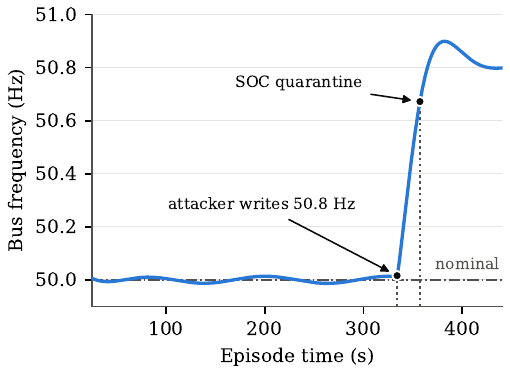}
    \caption{Measured auxiliary-bus frequency during the episode. The markers indicate the setpoint write and the quarantine 23~s later. Time is measured from the first recorded bus-signal sample (06:12:57.094937034 UTC on 20 November 2026). The displayed trace begins at approximately 25~s.}
    \label{fig:bus}
\end{figure}

During the displayed interval before the write, the measured bus frequency stays within 0.02~Hz of its nominal 50~Hz (Figure~\ref{fig:bus}).
It then rises above 50.5~Hz, peaks at 50.9~Hz, and settles at 50.8~Hz.
The first sample above 50.5~Hz was recorded at 350.200~s. Every subsequent sample through the last observation at 440.700~s remained above the threshold, giving an observed interval of 90.5~s.

\section{Conclusion}
\label{sec:conclusion}
\framework lets engineers and researchers combine process models, control programs, and physical devices in a local OT testbed.
In the dam scenario, a Linux laptop hosted the emulated plant and a Raspberry Pi ran the crest instruments and their controller.
The three subsystems used CANopen, Modbus TCP, OPC~UA, and MQTT. For software nodes, engineers configure the protocol bindings in the scenario description and can change them without editing the process models or control programs.
The same testbed recorded network traffic, agent decisions, and process measurements during a security experiment on the auxiliary power bus.

The defender first isolated the engineering workstation during normal operation.
Later, it correctly identified the source of an unauthorized setpoint change and quarantined it 23~s after the write.
The quarantine blocked further commands from that source, but the altered setpoint remained in effect.
The bus frequency stayed above 50.5~Hz for the final 90.5~s of the recorded trace.
Observing the network and the bus together made it possible to establish both when containment succeeded and what happened to the plant afterward.

In separate performance trials with the agents idle, recording increased median host CPU utilization from 4.53\% to 4.78\%, and all ten periodic nodes executed every scheduled step.
These measurements describe one scenario on one host.
Resource use depends on the components selected for an experiment.
Process fidelity also depends on the model and its solver: \framework advances Python models at a fixed step and supports FMUs with their own solvers.
For experiments with untrusted agents, the node containers share the host kernel, so the testbed should run on a dedicated host or in a dedicated virtual machine.

Future experiments will repeat the dam scenario with different defenders and response policies to measure how often a response contains the source and how often the process returns to its intended operating point.
A second direction concerns wireless communication.
We plan to model the effects of distance, obstacles, transmit power, and movement, first for Wi-Fi and subsequently for the planned LoRa, 5G, and IEEE~802.15.4 links.

\ifanonymous\else
\section*{CRediT authorship contribution statement}
\textbf{Francesco Altiero:} Conceptualization, Methodology, Software, Validation, Investigation, Data curation, Writing -- original draft, Writing -- review \& editing, Visualization, Supervision. \textbf{Domenico Cotroneo:} Conceptualization, Methodology, Software, Validation, Investigation, Data curation, Writing -- original draft, Writing -- review \& editing, Visualization, Supervision.

\section*{Declaration of competing interest}
The authors declare that they have no known competing financial interests or personal relationships that could have appeared to influence the work reported in this paper.
\fi

\section*{Data and code availability}
The source code of \framework is available at \url{https://github.com/checcoalt/heracles} under the GNU Affero General Public License, version~3. The repository also distributes the dam scenario, in a variant that runs without its physical devices, together with the scripts and the aggregated measurements of the experiments.

\section*{Declaration of generative AI and AI-assisted technologies in the manuscript preparation process}
During the preparation of this work the authors used Claude (Anthropic) to revise the language of the manuscript, to check its statements against the source code and the experimental data, and to write the scripts that plot the figures of the results.
The authors also used Codex (OpenAI) to revise the text and check the description of the performance trials against the experimental records.
After using these tools, the authors reviewed and edited the content as needed and take full responsibility for the content of the article.

\bibliographystyle{elsarticle-num}
\bibliography{bibliography}
\end{document}